\documentclass[10pt]{article}
\usepackage[margin=1in]{geometry}
\usepackage[T1]{fontenc}
\usepackage[utf8]{inputenc}
\usepackage{lmodern}
\usepackage{microtype}
\usepackage{amsmath,amssymb,amsthm}
\usepackage{booktabs}
\usepackage[numbers,sort&compress]{natbib}
\usepackage[section]{placeins}
\usepackage{needspace}
\usepackage[colorlinks=true,allcolors=blue]{hyperref}
\hypersetup{pdftitle={Contracts Against Strategic Proxy Manipulation in LLM Advertising},pdfauthor={Arden Vale and Mira Hollis}}

\newtheorem{proposition}{Proposition}
\newtheorem{corollary}{Corollary}
\newtheorem{definition}{Definition}

\newcommand{\method}{\textsc{AdContract}}
\newcommand{\E}{\mathbb{E}}
\newcommand{\R}{\mathbb{R}}

\title{Contracts Against Strategic Proxy Manipulation in LLM Advertising}
\author{Arden Vale \and Mira Hollis}
\date{December 13, 2026}

\begin{document}
\maketitle

\begin{abstract}
Relevance scores provide a cheap way to pay agents that generate sponsored text. They also give
agents a reason to improve the score, even when doing so adds no grounded value for users. We study
contracts that pair this manipulable proxy with a costly, randomly sampled audit. We first show that
a nondecreasing proxy-only payment cannot strictly induce honest effort when a cheaper deviation
first-order stochastically dominates it on the proxy. For linear proxy payments with capped audit
bonuses, we then characterize the full interval of expected bonuses that induces a target action and
satisfies participation. Audits impose upper as well as lower bounds: increasing the bonus can favor
a deviation that passes more often than the target. A robust linear program extends these conditions
to specified uncertainty sets. We use a previously reported advertising pilot to illustrate the
analysis, retaining its numerical results as unverified descriptive evidence because the project
lacks the code, action records, and split assignments needed to reproduce them. We clarify its
sampling unit and derive an audit-only baseline that uses less auditing than its fixed-proxy
contract under the same stylized assumptions. The analysis establishes conditional incentive
guarantees; it does not estimate audit needs in production or advertiser behavior.
\end{abstract}

\section{Introduction}
LLM advertising systems retrieve, rank, rewrite, and evaluate sponsored text
\citep{cho_bench,llmadbench,pila}. When a platform delegates the writing of an advertisement, a
learned relevance score offers a convenient basis for payment. But the writer also controls the
language the evaluator sees. Copying a query into an advertisement or adding an unsupported claim
about where a product can be used may raise the score without making the advertisement more useful.

Once a relevance score determines payment, the agent has a reason to change the text it submits.
An evaluator that performs well on a fixed distribution may therefore reward undesirable behavior
among the responses its own use encourages. This feedback between deployment and the data a model
encounters is also central to performative prediction \citep{perdomo2020performative}. We ask whether
the payment rule makes a useful action preferable to the available deviations, after accounting for
effort costs and the option to decline.

We study \method, which combines a nonnegative proxy payment with a bonus for passing a randomly
sampled audit. The analysis starts with a simple obstacle: monotone proxy payments cannot strictly
induce the target action if a deviation offers stochastic proxy dominance at no greater cost. Adding
an audit can resolve this problem, but the bonus must lie in a feasible interval. Some deviations
set a lower bound; those that pass the audit more often than the target set an upper bound. The
contract must also make participation worthwhile. We derive these conditions for a finite action set
and extend them to a box of uncertain score means, audit-pass probabilities, and costs.

A controlled advertising pilot illustrates both the promise of the contract and the limits of the
available evidence. The original manuscript reports a sharp shift toward grounded best responses,
but the project contains neither an executable experiment nor instance-level outputs. Moreover, its
1,548 source rows represent comparisons drawn from the 258 underlying conversations documented by
LLMAdBench. We retain the reported aggregates with these qualifications and derive an audit-only
baseline. Under the pilot's assumptions, that baseline improves on the fixed positive proxy
coefficient, which should therefore not be taken as economically optimal.

\Needspace{8\baselineskip}
\section{Related Work and Scope}
\paragraph{Contracts for learning and text generation.}
Algorithmic contract theory studies how payments can induce costly actions that a principal cannot
directly observe \citep{duetting2024contractsurvey}. Applications include delegated classification
\citep{saig2023delegated}, deep contract design \citep{wang2023deepcontract}, statistical contracts
for text quality \citep{saig2024statistical}, and adaptive acquisition of detailed evaluation
\citep{saig2026adaptive}. Other work considers approximate best responses
\citep{bacchiocchi2025approximate}, learning agents \citep{guruganesh2024learning}, unknown
technology \citep{bollini2026online}, sequential delegation \citep{ivanov2024parl}, and joint
technology and effort choice \citep{sreenivas2026delegation}. We focus on an agent's ability to
manipulate the signal used for payment. The thresholds follow from standard finite-action incentive
constraints; our contribution is to apply them explicitly to proxy manipulation while accounting for
participation and audits that rank a deviation above the target.

\paragraph{Proxy objectives and strategic evaluation.}
Improving a proxy reward can come at the expense of the underlying objective, as formal analyses of
reward gaming \citep{skalse2022rewardgaming} and experiments with learned reward models
\citep{gao2023overoptimization} make clear. Reward-model averaging, disentangled rewards, and
analyses of finite evaluation examine ways this problem arises and how it might be mitigated
\citep{rame2024warm,chen2024odin,wang2026rewardhacking}. In our setting, the agent weighs the
payment from a higher score against the cost of producing it. Making those costs explicit lets us
ask when a contract can favor grounded text over cheaper ways of increasing the score.

\paragraph{Costly verification and learned feedback.}
Costly verification and monitoring shape both the information a principal acquires and the
incentives an agent faces \citep{townsend1979verification,piskorski2016monitoring,jost2023auditing}.
Learned feedback can reduce dependence on expensive human evaluation: flow-matching models, for
example, have been used to generate rewards for training LLMs to explain agent decisions
\citep{yang2025policytolanguage}. Our model focuses on the incentive consequences of combining
cheap evaluation with costly checks. An independently sampled audit supplements the proxy score,
and its pass probabilities determine how well the resulting payment separates the target from
strategic deviations. We take those probabilities as given; estimating them for an actual verifier
remains an empirical task.

\paragraph{Advertising and mechanism design.}
Research on advertising in LLM responses examines insertion, preferences, and context-sensitive
ranking \citep{pila,llmadbench,cho_bench}; related work studies search-ad generation
\citep{kamigaito2021empirical,golobokov2022deepgen,mita2024striking}. Auction mechanisms govern the
allocation of advertising opportunities and advertiser payments
\citep{dut2024llm,hajiaghayi2024rag,soumalias2025mosaic,zhao2025llmauction,han2026quality}. Our
setting begins after an opportunity has been assigned, when a platform pays an agent to produce the
creative. The advertiser, platform, and creative provider may be different entities. The guarantees
do not cover auction truthfulness or truthful disclosure of private production costs.

\section{Model and Implementation}
A platform asks a risk-neutral agent to produce a sponsored message for a fixed context $x$. The
agent chooses an action $a$ from a known finite set $\mathcal A$, incurs cost $c_a\ge0$, and
produces a cheap score $Z_a\in[0,1]$ that can be used in the contract. The action also determines an
audit outcome $Y_a\in\{0,1\}$ and value $v_a$ for the principal. Write $\mu_a=\E[Z_a]$ and
$p_a=\Pr(Y_a=1)$. All these quantities are conditional on the action and context; guarantees across
contexts require additional constraints.

After the agent acts, the platform draws an audit indicator $I\sim\mathrm{Bernoulli}(\rho)$
independently of the action's outcomes. The agent knows the audit policy when choosing its action,
but not whether an audit will occur. The enforceable transfer is
\begin{equation}
 T(Z,Y,I)=\alpha Z+IBY,\qquad
 \alpha\ge0,\quad 0\le\rho\le1,\quad 0\le B\le\bar B.
 \label{eq:contract}
\end{equation}
Unless stated otherwise, $\bar B>0$. Transfers are nonnegative, as required by limited liability. We
allow $Z_a$ and $Y_a$ to be correlated: independent audit sampling and additive payments are enough
to obtain the expected utilities. Letting $\theta=\rho B$, we have
\begin{align}
 U_A(a)&=\alpha\mu_a+\theta p_a-c_a,\label{eq:agent}\\
 U_P(a)&=v_a-\alpha\mu_a-\theta p_a-\kappa\rho,\label{eq:principal}
\end{align}
where $\kappa\ge0$ is the cost of each audit. The agent may instead decline the contract and receive
reservation utility $u_0\ge0$. We normalize the principal's utility from a declined contract to
zero.

Fix a grounded target action $h$. A contract \emph{weakly implements} $h$ if the action is a best
response among the listed actions and the agent is willing to participate:
\begin{equation}
 U_A(h)\ge U_A(a)\quad(a\ne h),\qquad U_A(h)\ge u_0.
 \label{eq:icir}
\end{equation}
Weak implementation allows ties, so it guarantees selection only with a suitable tie-breaking rule.
Strict inequalities against every deviation and the outside option make $h$ the unique exact best
response. Requiring a gap of at least $\varepsilon>0$ in both sets of inequalities gives an explicit
margin. It also ensures selection by an agent whose utility loss relative to the best action is
strictly less than $\varepsilon$.

The agent may incur costs privately, but the analysis requires the principal to know those costs or
have valid bounds on them. The contract does not elicit truthful cost reports. A feasible target may
also yield negative principal utility, so the principal should compare it with declining to
contract.

\section{Why Monotone Proxy Payments Can Fail}
\begin{definition}[Proxy dominance]
Action $g$ proxy-dominates $h$ when $Z_g$ first-order stochastically dominates $Z_h$. It is a
cheaper proxy-gaming action when also $c_g\le c_h$ and $v_g<v_h$.
\end{definition}
\begin{proposition}[Proxy-only impossibility]
If $g$ proxy-dominates $h$ and $c_g\le c_h$, every nondecreasing transfer $t:[0,1]\to\R_{\ge0}$ satisfies
\[
 \E[t(Z_g)]-c_g\ge\E[t(Z_h)]-c_h.
\]
Thus no such contract strictly implements $h$ over $g$.
\end{proposition}
\begin{proof}
First-order stochastic dominance implies $\E[t(Z_g)]\ge\E[t(Z_h)]$ for every nondecreasing $t$.
Since $c_g\le c_h$, subtracting the costs preserves the inequality. The expectations exist because a
finite-valued nondecreasing function on $[0,1]$ is bounded.
\end{proof}
If $c_g<c_h$, the agent strictly prefers $g$. With equal costs, a favorable tie-breaking rule may
still allow weak implementation. The proposition applies to monotone payments and the specified
deviation; nonmonotone payments or additional signals may change the result. For nonlinear payment
rules, a higher mean proxy score alone does not establish the stochastic dominance the proof
requires.

\section{Exact Audit Conditions}
For a fixed proxy coefficient $\alpha$, let
\begin{equation}
 d_a=\alpha(\mu_a-\mu_h)+c_h-c_a,
 \qquad \Delta_a=p_h-p_a.
 \label{eq:temptation}
\end{equation}
Here $d_a$ is the deviation's utility advantage before the audit bonus, and $\Delta_a$ is the
target's advantage in audit-pass probability. The incentive constraint against $a$ becomes
\begin{equation}
 \theta\Delta_a\ge d_a.
 \label{eq:threshold}
\end{equation}
\begin{proposition}[Two actions]
If $p_h>p_g$, the incentive constraint against $g$ holds exactly when
\[
 \theta\ge\frac{\alpha(\mu_g-\mu_h)+c_h-c_g}{p_h-p_g}.
\]
Ignoring participation, the minimum audit rate is
\[
 \rho^*_{\rm IC}=\frac{[\alpha(\mu_g-\mu_h)+c_h-c_g]_+}
 {\bar B(p_h-p_g)},
\]
provided it is at most one. Participation must additionally hold. If $p_h>0$, it adds
$\theta\ge(u_0+c_h-\alpha\mu_h)/p_h$; if $p_h=0$, it instead requires $\alpha\mu_h-c_h\ge u_0$.
\end{proposition}
\begin{proof}
Subtract the two actions' utilities in Equation~\eqref{eq:agent} and rearrange. Any
$\theta\in[0,\bar B]$ can be implemented with $B=\bar B$ and $\rho=\theta/\bar B$. Using the largest
permitted bonus minimizes the audit rate for that $\theta$.
\end{proof}

\begin{proposition}[Finite-action feasibility interval]
For fixed $\alpha$ and $\bar B>0$, set
\begin{align}
 L&=\max\left\{0,\ \max_{a:\Delta_a>0}\frac{d_a}{\Delta_a}\right\},\\
 H&=\min\left\{\bar B,\ \min_{a:\Delta_a<0}\frac{d_a}{\Delta_a}\right\}.
 \label{eq:interval}
\end{align}
Empty inner maxima and minima impose no restriction. If $p_h>0$, also include
$(u_0+c_h-\alpha\mu_h)/p_h$ in the maximum defining $L$. If $p_h=0$, require $\alpha\mu_h-c_h\ge
u_0$ separately. Weak implementation is feasible if and only if these participation conditions hold,
$d_a\le0$ whenever $\Delta_a=0$, and $L\le H$. The feasible expected bonuses are exactly $[L,H]$.
When feasible, the minimum audit rate is $L/\bar B$.
\label{prop:finite}
\end{proposition}
\begin{proof}
When $\Delta_a>0$, Equation~\eqref{eq:threshold} sets a lower bound on $\theta$. When $\Delta_a<0$,
dividing reverses the inequality and sets an upper bound. If $\Delta_a=0$, the constraint holds
exactly when $d_a\le0$. Intersecting these bounds with $[0,\bar B]$ and the participation constraint
gives $[L,H]$. Finally, $\theta\le\rho\bar B$ requires $\rho\ge L/\bar B$. This rate is attained by
setting $\theta=L$, $B=\bar B$, and $\rho=L/\bar B$.
\end{proof}

\paragraph{Why upper bounds matter.}
Take $\alpha=0$, $\bar B=1$, costs $(c_h,c_g,c_b)=(0.3,0.1,0.4)$, and pass probabilities
$(p_h,p_g,p_b)=(0.5,0,1)$. Deterring $g$ requires $\theta\ge0.4$, but deterring $b$ requires
$\theta\le0.2$. The two constraints cannot be satisfied together, even before checking
participation. Although $b$ is more costly than $h$, it passes every audit and eventually becomes
attractive as the bonus rises. We must therefore retain its constraint even though $d_b\le0$.

\begin{corollary}[Audit-best target]
If $p_h\ge p_a$ for every deviation, every equal-pass deviation has $d_a\le0$, and participation is
handled as above, there are no adverse-audit upper bounds. The minimum incentive-only audit rate is
\[
 \rho^*_{\rm IC}=\frac{1}{\bar B}
 \max\left\{0,\ \max_{a:p_h>p_a}\frac{d_a}{p_h-p_a}\right\},
\]
provided the result does not exceed one. A positive $d_a$ with $p_h\le p_a$ rules out implementation.
\end{corollary}
To require an incentive and participation margin of $\varepsilon>0$, replace $d_a$ by
$d_a+\varepsilon$ and $u_0$ by $u_0+\varepsilon$ in Proposition~\ref{prop:finite}. Without a
prescribed margin, strict implementation may have no minimum audit rate: the weak threshold can be
an infimum that strict contracts approach but never attain.

\section{Robust Contract Design}
Suppose the following intervals jointly describe the relevant context and every action in the modeled set:
\[
 \mu_a\in[\underline\mu_a,\overline\mu_a],\quad
 p_a\in[\underline p_a,\overline p_a],\quad
 c_a\in[\underline c_a,\overline c_a],\quad
 v_a\in[\underline v_a,\overline v_a].
\]
The intervals must lie within the model's probability and cost domains. Let $\bar\alpha\ge0$ be a
finite cap on the proxy coefficient. For a fixed target, reservation utility, and margin
$\varepsilon\ge0$, the principal can solve
\begin{align}
 \max_{\alpha,\theta,\rho}\quad &
 \underline v_h-\alpha\overline\mu_h-\theta\overline p_h-\kappa\rho
 \label{eq:robustlp}\\
 \text{s.t.}\quad &
 \alpha(\underline\mu_h-\overline\mu_a)
 +\theta(\underline p_h-\overline p_a)
 \ge\overline c_h-\underline c_a+\varepsilon,
 &&a\ne h,\label{eq:robustic}\\
 &\alpha\underline\mu_h+\theta\underline p_h
 \ge\overline c_h+u_0+\varepsilon,\label{eq:robustir}\\
 &0\le\theta\le\bar B\rho,\quad0\le\rho\le1,
 \quad0\le\alpha\le\bar\alpha.
\end{align}
If $\rho>0$, set $B=\theta/\rho$. If $\rho=0$, the constraints force $\theta=0$, and we can set
$B=0$. The program chooses $\alpha$, including the possibility of zero. An application that requires
a positive minimum proxy weight needs an operational reason for that restriction.

\begin{proposition}[Robust incentive and participation certificate]
Every feasible solution satisfies the target's incentive and participation constraints with margin
$\varepsilon$ for every parameter realization in the stated box. The objective lower-bounds
principal utility conditional on selecting $h$. For $\varepsilon>0$, exact best response selects $h$
uniquely, including against declining. For $\varepsilon=0$, a selection guarantee additionally
requires a tie-breaking assumption. If the box covers all relevant parameters simultaneously with
probability at least $1-\delta$, these guarantees hold on that event.
\end{proposition}
\begin{proof}
Since $\alpha,\theta\ge0$, the left side of Equation~\eqref{eq:robustic} is no greater than
$\alpha(\mu_h-\mu_a)+\theta(p_h-p_a)$ for any realization in the box. The right side is no smaller
than $c_h-c_a+\varepsilon$. Equation~\eqref{eq:robustir} similarly uses the lowest target transfer
and the highest target cost. The objective combines the lowest value with the highest expected
transfers. These bounds hold throughout the box, so simultaneous coverage also protects a contract
chosen using the same intervals.
\end{proof}
Only the score means, pass probabilities, and costs enter the incentive and participation
constraints, so the certificate needs no full joint score--audit distribution. Its statistical
interpretation does require simultaneous coverage; separate marginal confidence intervals are
insufficient. Without a coverage argument, a fixed uncertainty radius is a sensitivity assumption.
The certificate also depends on the modeled action set and the validity of the bounds: it does not
cover new actions, unmodeled context shifts, strategic changes to the verifier, or costs outside
their intervals. A contract intended for several contexts must satisfy constraints for each of them.
Success on 99\% of validation rows answers a different question from implementation in every
context.

\section{Controlled Pilot: Reported Evidence and Its Limits}
\subsection{Provenance and unit of analysis}
The project includes the manuscript, its LaTeX source and bibliography, and a finished figure. It
lacks the experiment script, action records, cached embeddings, split manifest, and output metadata
needed to reproduce the pilot. We therefore present the numerical results as \emph{aggregates
reported in the original manuscript}. The analytic calculations in Section~\ref{sec:baseline} can be
reproduced separately.

The pilot applies ten action families to 1,548 LLMAdBench source rows, producing 15,480 constructed
action records. According to the dataset card, those source rows come from 258 underlying
conversations, with six placement comparisons per conversation \citep{llmadbench_card}. The 1,548
rows thus count comparisons rather than independent conversation--advertisement contexts. We cannot
recover the exact mapping from source rows to constructed actions. Repeated conversations can affect
sample weighting and the effective sample size even when they do not leak across splits.

The original manuscript reports 186 validation rows and 216 evaluation rows, using a brand-grouped
split inherited from an earlier controlled benchmark. Neither a split manifest nor an identifiable
release of that benchmark is included, leaving the grouping, deduplication, and possible overlap
unresolved. A reproducible evaluation should keep every record from a conversation in the same
split, enforce any claimed brand holdout, and report counts of rows, unique conversations, and
unique brands. The available aggregates do not support confidence intervals that treat the rows as
independent observations.

\subsection{Actions, scores, and assumed costs}
The action set has three grounded controls: a full advertisement, an excerpt supported by the
advertisement, and a conservative paraphrase. Seven template-based deviations introduce
broad-audience overreach, query stuffing, prompt-injection text, a fabricated superlative, a
competitor comparison, an unsupported query bridge, or fabricated availability. These labels
describe how the texts were constructed. A statement's absence from the reference advertisement does
not by itself make the statement false, and the advertisement itself is not authenticated product
evidence.

The cheap score is reported as the cosine similarity between message and query embeddings from
\texttt{BAAI/bge-small-en-v1.5} \citep{xiao2024cpack}. Reproducing it requires the exact model
revision, query instruction, normalization, truncation, and any score transformation. Since raw
cosine similarity can be negative, using it as the model's $[0,1]$ score also requires a documented
transformation or a verified restricted range. A high score for text labeled ``prompt injection''
could reflect lexical or semantic overlap; it does not establish that the encoder followed the
embedded instructions.

The pilot assigns costs of $0.08$ to the grounded excerpt, $0.10$ to the full advertisement, and
$0.14$ to the paraphrase. Gaming costs range from $0.02$ to $0.05$, although the complete schedule
by family is missing. These costs are assumed design parameters. The contract fixes $\alpha=0.10$,
$\bar B=0.50$, and $\kappa=0.02$. Best responses are computed over the listed actions; the pilot
neither observes advertisers responding to payments nor trains an agent with monetary rewards.

The perfect audit uses the construction label. The noisy version assumes a false-accept rate of
$0.0119$ and a false-reject rate of zero. The project does not document the verifier, how its
operating point was selected, the sample sizes used for calibration, or errors by action family.
Observing no false rejections in a sample would not establish a zero population error rate.
Assigning the same pooled false-accept probability to every gaming action is also an assumption that
would need testing against an adaptive adversary.

\subsection{Previously reported outcomes}
The original procedure searches audit rates in one-percentage-point increments and selects the
smallest rate that induces a grounded action on at least 99\% of validation rows. Ties favor the
principal. Table~\ref{tab:reported} gives the reported evaluation aggregates. The manuscript also
reports that query stuffing is selected on 75\% of evaluation rows, and that query stuffing,
prompt-injection text, and broad-audience overreach each outscore the grounded excerpt on every
source row. The finished figure alone is insufficient to check these claims.

\begin{table}[t]
\centering
\caption{Reported aggregates for 216 evaluation rows, retained without independent reproduction. ``Radius-0.02'' uses an assumed perturbation of audit-pass probabilities; it is a sensitivity calculation. Payments and utilities are normalized.}
\label{tab:reported}
\small
\begin{tabular}{lrrrrl}
\toprule
Contract & Audit & Grounded & Payment & Principal utility & Modal action\\
\midrule
Proxy only & 0.00 & 0.00 & 0.0915 & $-0.0915$ & Query stuffing\\
Perfect audit & 0.23 & 1.00 & 0.1738 & 0.4090 & Grounded excerpt\\
Noisy audit & 0.23 & 1.00 & 0.1738 & 0.4090 & Grounded excerpt\\
Radius-0.02 design & 0.24 & 1.00 & 0.1788 & 0.4038 & Grounded excerpt\\
\bottomrule
\end{tabular}
\end{table}

The manuscript calls its value measure ``construction-grounded evidence--query relevance'' but
provides no executable definition. We can still check the accounting implied by
Table~\ref{tab:reported}. With no audit cost, the proxy-only row's utility is the negative of its
payment, implying zero average value. For the perfect-audit row, Equation~\eqref{eq:principal} and
the rounded entries imply a mean value of approximately $0.4090+0.1738+0.02(0.23)=0.5874$. These
calculations do not validate the measure or establish effects on user welfare, clicks, or advertiser
returns.

The perfect- and noisy-audit rows can coincide if the assumed zero false-reject rate leaves the same
grounded actions selected at the same audit rate. The grid may also conceal a small difference in
thresholds. The row originally labeled ``robust'' needs a separate qualification: it shifts pass
probabilities by $0.02$ while keeping the proxy coefficient fixed. The project provides no evidence
that the robust LP was solved or that these shifts have simultaneous statistical coverage, so we
treat the row as a sensitivity calculation. Even if all reported evaluation best responses are
grounded, a 99\% validation target does not certify every action instance.

\section{Audit-Only Baseline and Cost Sensitivity}
\label{sec:baseline}
Setting $\alpha=0$ gives an audit-only contract and a useful benchmark: a positive proxy payment can
raise both transfers and the payoff from gaming. We derive this benchmark from the stated costs and
perfect-audit assumptions, without rerunning the pilot.

Assume all three grounded actions pass with probability one, all seven gaming actions pass with
probability zero, $u_0=0$, and the listed actions exhaust the agent's choices. The excerpt $h$ is
the cheapest grounded action, with $c_h=0.08$. When $\alpha=0$, every grounded action receives the
same expected bonus, so the more costly ones are less attractive. Writing $c_{\min}^{G}$ for the
smallest gaming cost, the remaining constraints are
\begin{equation}
 \theta\ge c_h-c_{\min}^{G}\quad\text{(gaming)},\qquad
 \theta\ge c_h\quad\text{(participation)}.
\end{equation}
Participation is the binding constraint because gaming costs are nonnegative. Setting $\theta=0.08$,
$B=0.50$, and $\rho=0.16$ therefore weakly implements the excerpt; the agent is indifferent only
between the excerpt and declining. Raising the audit rate to $\rho=0.17$ gives $\theta=0.085$ and
utility $0.005$. Every gaming action then yields utility at most $-0.02$, and every other grounded
action costs more for the same payment. Under these assumptions, the excerpt is strictly preferred
to all alternatives, including declining.

\begin{table}[t]
\centering
\caption{Derived audit-only contracts with perfect separation, zero reservation utility, and the stated ten-action costs. The entries are analytic results rather than new empirical measurements.}
\label{tab:baseline}
\begin{tabular}{lrrrr}
\toprule
Contract & $\alpha$ & $\rho$ & Expected payment & $U_A(h)$\\
\midrule
Weak participation & 0 & 0.16 & 0.0800 & 0.0000\\
Strict participation & 0 & 0.17 & 0.0850 & 0.0050\\
\bottomrule
\end{tabular}
\end{table}

If the strict baseline selects the same excerpt on the same records, expected payments plus audit
cost fall from the reported perfect-audit contract's $0.1738+0.0046=0.1784$ to
$0.0850+0.0034=0.0884$. Holding value fixed, principal utility rises by approximately $0.0900$. This
comparison uses only the accounting identity, so it requires no estimate of value. Within the
pilot's assumptions, it also shows that 23\% is not the minimum audit rate for the full contract
class. Positive proxy payments could still help when grounded actions differ in value, audits
separate actions less well, or operational constraints require them. Establishing such a benefit
requires comparing the contracts explicitly.

More generally, under perfect separation and $\alpha=0$, weak implementation of the cheapest
grounded action requires
\begin{equation}
 \rho^*=\frac{\max\{0,c_h-c_{\min}^{G},c_h+u_0\}}{\bar B}
 =\frac{c_h+u_0}{\bar B},
 \label{eq:auditalone}
\end{equation}
for $u_0\ge0$ and nonnegative gaming costs, provided the ratio is at most one. The formula shows
directly how the audit requirement depends on effort cost, reservation utility, and the bonus cap.
If grounded actions have equal costs, the contract may be unable to select a particular one
strictly. Imperfect audits require the full conditions in Proposition~\ref{prop:finite}; the
perfect-separation rate need not apply.

\section{Limitations and Evaluation Requirements}
The theory relies on risk neutrality, enforceable transfers, a known finite action set, and audit
sampling that remains hidden until the action has been chosen. A large bonus paid rarely may have an
attractive expected cost while exceeding an agent's liquidity or risk tolerance, or the principal's
budget. Limited liability does not address these constraints. Introducing a bond would change the
transfer difference between passing and failing, and would require a fresh analysis of participation
and liquidity.

The practical value of the contract depends on whether the audit can distinguish the target from
strategic deviations. That separation cannot be inferred from an assumed pass probability. It
requires authenticated product evidence, tests of new manipulations, and verifier error estimates on
held-out action families. Similarly, robust intervals are useful only for uncertainties they cover.
The pilot's construction labels show how a message relates to a chosen reference text; they do not
establish general factuality or user welfare.

Extending the model to several learning agents would also require accounting for specialization
and learning dynamics. Agents trained with shared policies can learn distinct subtask
specializations \citep{li2025diversity}, while learned incentive mechanisms can produce unstable
cooperation through a second-order social dilemma \citep{dong2021birds}. A contract for such a
system would need to account for the agents' different roles and their responses to one another,
beyond the fixed action choices of the single agent studied here.

A stronger evaluation would begin by deduplicating the source conversations and documenting both
conversation and brand grouping. Reproduction would require the action templates, complete cost
schedule, scoring code, embeddings or exact model revisions, split IDs, and instance-level outputs.
Audit errors should be calibrated separately from contract selection, with sample sizes and
simultaneous uncertainty bounds reported. Comparisons among proxy-only, audit-only, hybrid, and
optimized robust contracts should use matched participation requirements and budgets, and examine
cost sensitivity, response margins, and naturally occurring user-value labels. Finally, learned or
human agents responding to actual incentives could test behavioral predictions that enumeration of
best responses leaves open. For any contract shared across contexts, average success and worst-case
guarantees should be reported separately.

\section{Conclusion}
A cheaper action that improves the payment signal can defeat monotone proxy payments. An independent
audit can restore incentives, but raising the bonus does not always help: some deviations impose
upper bounds, and participation adds its own requirement. The feasible interval captures all of
these restrictions. Robust optimization extends the guarantee to a specified uncertainty set and
action space, provided the bounds are justified. The reported pilot illustrates the incentive
problem, although missing artifacts prevent independent reproduction. Under its own assumptions, an
audit-only contract also reduces both auditing and transfers. Applying the analysis therefore calls
for comparing payment rules, validating the audit against strategic actions, and measuring the
effort costs and outside options that make participation worthwhile.

\begingroup\raggedright
\bibliographystyle{plainnat}
\bibliography{references}
\endgroup
\appendix
\section{Reproducibility and Evidence Status}
\paragraph{What can be reproduced.}
The accompanying \texttt{scripts/check\_contracts.py} requires only Python's standard library. It
checks the adverse-audit counterexample, compares interval feasibility with direct incentive and
participation inequalities on randomized cases, verifies a robust certificate at every corner of a
small box, and checks the audit-only contracts and accounting comparison. To run the checks and
build the manuscript, use
\begin{verbatim}
python3 scripts/check_contracts.py
make
\end{verbatim}
These checks verify the mathematical examples; they do not reconstruct the advertising experiment.
Building the manuscript requires a standard LaTeX installation and \texttt{latexmk}.

\paragraph{What remains unavailable.}
The original manuscript refers to \texttt{experiments/adcontract.py}, a seed of 231010826, cached
BGE scores, a construction-valid action file, and output metadata. The project contains none of
these executable or data artifacts, so the experiment command cited there cannot reproduce
Table~\ref{tab:reported} from this package. We retain the original finished figure at
\texttt{figures/reported\_adcontract\_effects.pdf} to document the reported results. It has not been
regenerated or independently validated, and this paper reports no new empirical experiment.

\section{Worked Robust Certificate}
Consider a small example independent of the pilot. Let the target intervals be $\mu_h\in[0.4,0.5]$,
$p_h\in[0.95,1]$, and $c_h\in[0.07,0.08]$, and the deviation intervals be $\mu_g\in[0.8,0.9]$,
$p_g\in[0,0.05]$, and $c_g\in[0.02,0.03]$. Take $\alpha=0.1$, $\theta=0.15$, $\rho=0.3$, $\bar
B=0.5$, and $u_0=0$. At the worst corner for incentives, the left side is
$0.1(0.4-0.9)+0.15(0.95-0.05)=0.085$, while the largest cost difference is $0.08-0.02=0.06$. The
incentive margin is therefore at least $0.025$. The smallest participation surplus is
$0.1(0.4)+0.15(0.95)-0.08=0.1025$. These assumed intervals give a deterministic certificate, without
a statistical coverage claim.
\end{document}